\documentclass[11pt,letterpaper]{article}
\usepackage[T1]{fontenc}
\usepackage{amsmath,amsthm}
\usepackage{newpxtext,newpxmath}
\usepackage[letterpaper,textwidth=6.35in,textheight=9.0in,centering,
            headheight=14pt,headsep=16pt,footskip=28pt]{geometry}
\usepackage{microtype,xcolor,booktabs}
\definecolor{link}{RGB}{16,72,96}
\usepackage[colorlinks=true,allcolors=link,bookmarksnumbered=true]{hyperref}
\usepackage{orcidlink}
\usepackage[noabbrev]{cleveref}
\hypersetup{
 pdftitle={Entropy minimization by spin alignment on three quantum systems},
 pdfauthor={Shumit Mitra},
 pdfsubject={Quantum information theory},
 pdfkeywords={spin alignment, von Neumann entropy, Renyi entropy, shifted determinants}}
\newtheorem{theorem}{Theorem}
\newtheorem{lemma}[theorem]{Lemma}
\newtheorem{corollary}[theorem]{Corollary}
\newcommand{\HH}{\mathcal H}
\newcommand{\C}{\mathbb C}
\newcommand{\id}{\mathbf 1}
\newcommand{\al}{\mathrm{al}}
\newcommand{\op}[1]{\hat{#1}}
\newcommand{\ket}[1]{\lvert #1\rangle}
\newcommand{\bra}[1]{\langle #1\rvert}
\newcommand{\pr}[1]{\ket{#1}\!\bra{#1}}
\newcommand{\F}{\mathcal F}
\DeclareMathOperator{\Tr}{Tr}
\DeclareMathOperator{\rank}{rank}

\newcommand{\para}[1]{\par\smallskip\noindent\textbf{#1}\enspace\ignorespaces}
\title{\vspace{-1.4em}\bfseries Entropy minimization by spin alignment\\on three quantum systems}
\author{%
  \href{https://orcid.org/0009-0008-0610-6152}{\textcolor{black}{\textbf{Shumit Mitra}}}%
  \,\orcidlink{0009-0008-0610-6152}\\[0.25ex]
  \normalsize\itshape California Institute of Technology, Pasadena, CA 91125, USA}
\date{\normalsize December 21, 2026}

\begin{document}
\maketitle
\vspace{-2em}

\begingroup
\setlength{\leftmargini}{0pt}
\linespread{1}\selectfont
\begin{abstract}
Can entanglement help minimize the entropy of a mixture of quantum
states? Consider three quantum systems. A source randomly selects
a subset of them. We may prepare the selected systems in any joint state,
while each remaining system independently receives its prescribed
background state. Once we forget which subset was selected, how small
can the entropy of the resulting mixture be?

We prove the three-site spin alignment conjecture in its entropy form
for arbitrary finite dimensions, even when the background states differ.
A simple preparation is optimal. For each system, fix an eigenvector
corresponding to the largest eigenvalue of its background state.
Whenever that system is selected, prepare it independently in this
pure state. This minimizes every R\'enyi entropy of order
$0\leq\alpha\leq2$, including the von Neumann entropy. We characterize
all minimizing preparations for $0<\alpha\leq2$.

For any finite number of systems, we also characterize all preparations
that maximize purity. These are exactly the preparations that minimize
each integer-order R\'enyi entropy of order at least two. All results
hold for arbitrary selection probabilities and are formalized in Lean~4.
\end{abstract}
\endgroup

\section{The alignment problem}\label{sec:problem}

Consider three spin-$\tfrac12$ particles $A$, $B$ and $C$. A source
chooses $AB$, $AC$ or $BC$, each with probability $1/3$. We may specify
a different joint state for each pair. The remaining spin is prepared
independently in a fixed \emph{background state}, a mixture of spin up
with probability $3/4$ and spin down with probability $1/4$.

Once we forget which pair was chosen, how small can we make the
von Neumann entropy of the three spins? This entropy measures how
mixed the state is. It equals the Shannon entropy of the eigenvalues
of the density matrix.

Suppose we prepare both selected spins up. All three then point up
with probability $3/4$. For $A$ alone to point down, the source must
choose $BC$ and the background spin at $A$ must point down. Each
configuration with one spin down thus has probability $(1/3)(1/4)=1/12$.
The mixture is diagonal in the spin basis, so its nonzero eigenvalues
are $3/4,1/12,1/12,1/12$.

Could entangling the chosen spins lower the entropy? An entangled
state cannot be written as a mixture of states in which the two spins
are prepared independently. Conditional on the chosen pair, the
three-spin state has nonzero eigenvalues $3/4,1/4$ whenever the pair
is in a pure state.
What can change is how the three states overlap in the mixture.

Theorem~\ref{thm:main} shows that preparing both spins up already
attains the minimum. Spin up is the eigenstate of the background
with the larger eigenvalue. Leditzky et al.~\cite[Sec.~6]{LLSSS}
conjectured that this \emph{spin alignment} rule minimizes entropy
for a common background. We prove it for three sites with possibly
different backgrounds and any distribution on the eight subsets
of $\{A,B,C\}$.

\clearpage
\para{Notation.}
We use kets $\ket v$ for vectors and hats for operators. The bra
$\bra v$ is the adjoint of $\ket v$. A Hermitian operator $\op X$
equals its adjoint $\op X^*$.
It is positive semidefinite if
$\bra v\op X\ket v\ge0$ for all $\ket v$, and positive definite
if the inequality is strict for nonzero vectors.
We write $\id$ for the identity and $\op X\ge\op Y$ if
$\op X-\op Y$ is positive semidefinite. A density matrix is positive
semidefinite with trace one. A rank-one density matrix $\pr v$,
with $\ket v$ a unit vector, represents a \emph{pure} state.
Density matrices of higher rank represent \emph{mixed} states.

\para{Branches and alignment.}
Let $V=\{A,B,C\}$. At site $i$ fix a finite-dimensional complex Hilbert
space $\HH_i$ and a background density matrix $\op Q_i$. Choose a unit
vector $\ket{e_i}$ satisfying
\[
   \op Q_i\ket{e_i}=q_i\ket{e_i},\qquad q_i=\lambda_{\max}(\op Q_i).
\]
If the largest eigenvalue is degenerate, choose one such vector and
use it whenever site $i$ is chosen. For $I\subseteq V$ write
\[
 \HH_I=\bigotimes_{i\in I}\HH_i,\qquad
 \op Q_I=\bigotimes_{i\in I}\op Q_i,\qquad
 \ket{e_I}=\bigotimes_{i\in I}\ket{e_i}.
\]
We write $A$ for $\{A\}$, $AB$ for $\{A,B\}$, and similarly for
other subsets. Write $I^c=V\setminus I$.

The source chooses $I$ with probability $p_I$, where $p_I\ge0$ and
$\sum_{I\subseteq V}p_I=1$. We call this outcome a \emph{branch}.
The sites in $I$ are \emph{free} because we may choose any joint
density matrix $\op\varrho_I$ on $\HH_I$. The collection of choices
$(\op\varrho_I)_{I\subseteq V}$ is a \emph{preparation}. Different
branches need not agree on shared sites. For example, ignoring $C$
in $\op\varrho_{ABC}$ need not give $\op\varrho_{AB}$.

Sites outside $I$ receive their backgrounds independently of one
another and of the free sites. Labels specify the tensor factors.
Thus $\op\varrho_{AC}\otimes\op Q_B$ places $\op Q_B$ at the middle
site in the order $A,B,C$.

The mixture and the \emph{aligned mixture} on $\HH=\HH_V$ are, respectively,
\begin{equation}\label{eq:states}
 \op H=\sum_{I\subseteq V}p_I\,\op\varrho_I\otimes\op Q_{I^c},
 \qquad
 \op H_{\al}=\sum_{I\subseteq V}p_I\,\pr{e_I}\otimes\op Q_{I^c}.
\end{equation}
Empty tensor products are scalars, with $\HH_\varnothing=\C$ and
$\op\varrho_\varnothing=\op Q_\varnothing=\ket{e_\varnothing}=1$.
The empty branch therefore contributes $p_\varnothing\op Q_V$, and
the full branch contributes $p_V\op\varrho_V$ to $\op H$.

\para{Entropies.}
For a density matrix $\op X$ with eigenvalues $x_k$ counted with
multiplicity, the von Neumann entropy is
$S_1(\op X)=-\sum_k x_k\log x_k$. We use natural logarithms and
set $0\log0=0$. The other R\'enyi entropies are
\[
 S_\alpha(\op X)=\frac{\log\Tr(\op X^\alpha)}{1-\alpha}
       \quad(\alpha>0,\ \alpha\ne1),\qquad
 S_0(\op X)=\log\rank\op X .
\]
We apply matrix functions to eigenvalues in an orthonormal eigenbasis.
Thus $\Tr(\op X^\alpha)=\sum_k x_k^\alpha$ for $\alpha>0$.
The \emph{purity} of $\op X$ is $\Tr(\op X^2)$, so
$S_2(\op X)=-\log\Tr(\op X^2)$.

\begin{theorem}[Three-site spin alignment]\label{thm:main}
For the mixtures in \eqref{eq:states},
\begin{align}
 \det(t\id+\op H)&\ge \det(t\id+\op H_{\al}) &&(t>0),\label{eq:det}\\
 S_\alpha(\op H)&\ge S_\alpha(\op H_{\al}) &&(0\le\alpha\le2).\label{eq:ent}
\end{align}
Equality at $\alpha=1$ holds exactly when $\op H$ and $\op H_{\al}$
have the same eigenvalues with the same multiplicities.
\end{theorem}

\clearpage
Zero weights and singular backgrounds are allowed.
If each site receives its background with positive probability and each
background has a simple largest eigenvalue, every minimizer of $S_1$
agrees with alignment on all positive-weight branches (Corollary~\ref{cor:unique}).

\para{Why this question arises.}
Leditzky et al.~\cite[Secs.~5--6]{LLSSS} studied the coherent
information of platypus channels, the receiver's entropy minus
the environment's. In their problem the subset probabilities fix
the receiver's entropy. The environment has state $\op H$ in
\eqref{eq:states} with a common background, so minimizing its entropy
maximizes coherent information.

\para{Why compare determinants?}
For a common background, Alhejji and Knill~\cite[Sec.~III]{AK} conjectured
that the aligned spectrum \emph{majorizes} every admissible spectrum.
For each $k$, the sum of the $k$ largest eigenvalues of $\op H_{\al}$ would
then be at least the corresponding sum for $\op H$. Alhejji~\cite[Proposition~4.4]{A}
proved this for two sites. For three qubits (two-dimensional systems), Song and Chen~\cite[Sec.~II]{SC}
found a violation at $k=3$ for equally likely pairs and backgrounds
$\id/2$. Alignment still minimizes $S_\alpha$ for all $\alpha\ge0$
(Appendix~\ref{sec:universal}). Zhang and Wang~\cite{ZW} report majorization
for three qubits with a common background when the free states are reductions
of one joint state.

A weaker comparison suffices. For eigenvalues $x_k$ of $\op H$,
$\log\det(t\id+\op H)=\sum_k\log(t+x_k)$. By concavity of $\log$,
majorization would give~\eqref{eq:det}. We prove~\eqref{eq:det} directly.
Jozsa and Mitchison~\cite[Eq.~(13)]{JM} express entropy as an integral
of this log determinant with correction terms depending only on dimension
and trace. These terms cancel when we subtract the two von Neumann
entropies, giving~\eqref{eq:gap}.

\para{Idea of the proof.}
OpenRSI-Physics~\cite{D14} reports a Lean proof for three qubits
using shifted determinants. As in Alhejji's two-site
proof~\cite[Proposition~4.4]{A}, we set aside the full branch.
This leaves at most three branches with any given site free.
We align one site at a time, preserving all branch weights, then
restore the full branch using an eigenvalue bound.

\para{Related results.}
Leditzky et al.~\cite[Sec.~6.5]{LLSSS} proved that alignment maximizes
purity for a common background.
Ahmed, Smith and Wu~\cite[Proposition III.10]{ASW} treated order two
for any number of pairs with one free site per pair and the same
two prescribed backgrounds in each pair. For a common background,
Alhejji and Knill~\cite[Secs.~IV.B--C]{AK} proved majorization for
states diagonal in a fixed product eigenbasis and showed that alignment
maximizes the Schatten norm $(\Tr\op H^m)^{1/m}$ for arbitrary states
and every integer $m\ge2$.

Song et al.~\cite[Theorem~4]{SWTF} compared shifted determinants for
identical depolarizing channels on one joint input.
Tripodo~\cite[Corollary~6.2]{T} reports $S_1$ alignment for independent
site choices on qubits. For $AB,AC,BC$ with maximally mixed backgrounds
and pair weights proportional to the omitted site's dimension, he also
characterizes all $S_1$ minimizers~\cite[Theorem~13.1]{T}.

\section{Where the three constraints come from}\label{sec:example}

Fix $t>0$ and write $F_t(\op X)=\log\det(t\id+\op X)$ for $\op X\ge0$.
Remove the full branch without rescaling, so
$\op H_0=\op H-p_{ABC}\op\varrho_{ABC}$ has trace $1-p_{ABC}$.
Group the terms by whether $A$ is free.
\begin{equation}\label{eq:h0}
\begin{aligned}
 \op H_0={}&\op Q_A\otimes
  \bigl(p_\varnothing\op Q_B\otimes\op Q_C
       +p_B\op\varrho_B\otimes\op Q_C
       +p_C\op Q_B\otimes\op\varrho_C+p_{BC}\op\varrho_{BC}\bigr)\\
 &+p_A\op\varrho_A\otimes\op Q_B\otimes\op Q_C
      +p_{AB}\op\varrho_{AB}\otimes\op Q_C
      +p_{AC}\op\varrho_{AC}\otimes\op Q_B .
\end{aligned}
\end{equation}
Only the second line has $A$ free. We want to put $\pr{e_A}$ at
$A$ in each of its positive-weight terms while preserving their
traces and without increasing $F_t(\op H_0)$.

\clearpage
\para{Reading the coefficients.}
First suppose the free states on $A,AB,AC$ are pure,
$\op\varrho_I=\pr{\psi_I}$. Choose an orthonormal basis
$\{\ket a\}_{a=1}^d$ of $\HH_A$ with $\ket1=\ket{e_A}$, where
$d=\dim\HH_A$. Scale each vector so its squared norm is the branch probability.
\begin{align*}
 \sqrt{p_A}\,\ket{\psi_A}&=\sum_a s_a\ket a,\\
 \sqrt{p_{AB}}\,\ket{\psi_{AB}}&=\sum_a\ket a\otimes\ket{b_a},\\
 \sqrt{p_{AC}}\,\ket{\psi_{AC}}&=\sum_a\ket a\otimes\ket{c_a}.
\end{align*}
Read down a column to recover one expansion. Read across a row to
see which coefficients accompany the same basis vector at $A$.
\begin{center}
\setlength{\tabcolsep}{10pt}
\renewcommand{\arraystretch}{1.12}
\begin{tabular}{@{}lccc@{}}
\toprule
Basis vector at $A$ & Branch $A$ & Branch $AB$ & Branch $AC$\\
 & Scalar & Vector on $B$ & Vector on $C$\\
\midrule
$\ket1=\ket{e_A}$ & $s_1$ & $\ket{b_1}$ & $\ket{c_1}$\\
$\ket2$ & $s_2$ & $\ket{b_2}$ & $\ket{c_2}$\\
$\vdots$ & $\vdots$ & $\vdots$ & $\vdots$\\
$\ket d$ & $s_d$ & $\ket{b_d}$ & $\ket{c_d}$\\
\midrule
Sum of squared norms & $p_A$ & $p_{AB}$ & $p_{AC}$\\
\bottomrule
\end{tabular}
\end{center}
For qubits $A,B$ with orthonormal bases labelled $1,2$, take
$\ket{\psi_{AB}}=(\ket1_A\otimes\ket1_B+\ket2_A\otimes\ket2_B)/\sqrt2$.
The $AB$ entries are $\sqrt{p_{AB}/2}\ket1_B$ and $\sqrt{p_{AB}/2}\ket2_B$.

\para{Why use one map?}
The branches $A,AB,AC$ enter the determinant through the second line
of the formula for $\op H_0$ in~\cref{eq:h0} (we denote this sum by
$\op X$). In each of these branches, we apply the same operator
$\op L=\ket{e_A}\bra v$ to site $A$ and the identity to sites $B$ and $C$.
This replaces $\op X$ by $(\op L\otimes\id)\op X(\op L^*\otimes\id)$.
Since $\op L\ket a=\langle v\mid a\rangle\ket{e_A}$, only the first row of the table remains,
\[
 \sum_a\langle v\mid a\rangle s_a,\qquad
 \sum_a\langle v\mid a\rangle\ket{b_a},\qquad
 \sum_a\langle v\mid a\rangle\ket{c_a}.
\]
The required squared norms $p_A,p_{AB},p_{AC}$ impose three constraints
on the same $\ket v\in\HH_A$.

\para{The constraints for arbitrary states.}
We now allow the free states to be mixed. For each branch
$I=A,AB,AC$ with $p_I>0$, define
\[
  \op\varrho'_I=(\op L\otimes\id)\op\varrho_I(\op L^*\otimes\id),
\]
where the identity acts on $I\setminus\{A\}$.
The operator $\op\varrho'_I$ is positive semidefinite, but its trace
need not be one. The transformed branch has weight $p_I\Tr(\op\varrho'_I)$.
To preserve $p_I$, we must choose $\op L$ so that $\Tr(\op\varrho'_I)=1$
for each such branch. This makes each $\op\varrho'_I$ a density matrix.
For pure states, these are exactly the squared-norm constraints above.

Each constraint depends only on the reduced state
$\op\sigma_I=\Tr_{I\setminus\{A\}}\op\varrho_I$ on $A$.
By cyclicity of the trace and the definition of the partial trace,
the constraint becomes
\begin{equation}\label{eq:normal}
   \Tr(\op\varrho'_I)=\Tr\bigl(\op\varrho_I(\op T\otimes\id)\bigr)
   =\Tr(\op\sigma_I\op T)=1,\qquad
   \op T=\op L^*\op L=\pr v .
\end{equation}
For example, $\op\sigma_I=\id/2$ on a qubit forces $\langle v\mid v\rangle=2$.

\pagebreak[3]
\section{Rank reduction and the local determinant bound}\label{sec:local}

\para{Finding a rank-one minimizer.}
We seek a vector $\ket v$ that satisfies the normalization constraints
in~\eqref{eq:normal} and lets us align site $A$ without increasing the
shifted determinant. In Lemma~\ref{lem:local} we do this by minimizing
a continuous concave function of $\op T=\pr v$.

We temporarily allow $\op T\ge0$ to have any rank. The operators
satisfying the trace constraints then form a convex set containing the
identity, since $\Tr(\op\sigma_I\id)=1$ for every reduced state.

The constraints leave $\op T$ unrestricted along directions where all
the reduced states vanish. To obtain a bounded set, we restrict $\op T$
to the \emph{support} of their sum, the span of its eigenvectors with
positive eigenvalues. The projection $\op P$ onto this support still
satisfies every trace constraint.

For three branches, the traces in~\eqref{eq:normal} agree exactly
when two differences vanish. Huang and Zhang~\cite[Theorem~2.1]{HZ}
show how to keep both differences zero in each rank-one summand,
which we can then rescale to satisfy~\eqref{eq:normal}.
We use the extreme-point argument of Chiribella~\cite[Theorem~1 and
Corollary~2]{Chir} to find a rank-one minimizer $\op T=\pr v$ and
recover $\op L=\ket{e_A}\bra v$.

\begin{lemma}\label{lem:rank}
Let $\op\sigma_1,\ldots,\op\sigma_m$ be density matrices on a
finite-dimensional complex Hilbert space, with $1\le m\le3$. Let
$\op P$ be the orthogonal projection onto the support of
$\sum_j\op\sigma_j$. Define the set
\begin{equation}\label{eq:constraints}
 \F=\{\op T\ge0:\ \op T=\op P\op T\op P,\quad
          \Tr(\op\sigma_j\op T)=1\ \text{for }1\le j\le m\}.
\end{equation}
Then $\F$ is nonempty, compact and convex. Every extreme point of
$\F$ has rank one. Consequently, every continuous concave function
$f:\F\to\mathbb R$ has a minimizer of the form $\op T=\pr v$
with $\op P\ket v=\ket v$.
\end{lemma}
\begin{proof}
We first check that $\op P\in\F$. Write $\op S=\sum_j\op\sigma_j$.
If $\ket w$ lies in the kernel of $\op S$, then
\[
  0=\bra w\op S\ket w=\sum_j\|\op\sigma_j^{1/2}\ket w\|^2.
\]
Every term is nonnegative, so each $\op\sigma_j$ vanishes on the
kernel of $\op S$. Thus $\op\sigma_j\op P=\op\sigma_j$ and
$\Tr(\op\sigma_j\op P)=\Tr\op\sigma_j=1$ for every $j$.
Since $\op P$ is an orthogonal projection, it also satisfies the
positivity and support conditions in~\eqref{eq:constraints}.
Hence $\op P\in\F$.

\para{Why is $\F$ compact and convex?}
The positive semidefinite operators form a closed convex set.
The remaining conditions in~\eqref{eq:constraints} are linear equations
in $\op T$, so imposing them preserves closedness and convexity.
It remains to show that $\F$ is bounded.

Let $c$ be the smallest positive eigenvalue of $\op S$.
On the range of $\op P$ every eigenvalue of $\op S$ is at least $c$,
so $\op S\ge c\op P$. For $\op T\in\F$, the operator
$\op T^{1/2}(\op S-c\op P)\op T^{1/2}$ is therefore positive semidefinite.
Its trace is nonnegative. Using cyclicity of the trace and
$\op P\op T=\op T$, we obtain
\[
  c\Tr\op T=c\Tr(\op P\op T)\le\Tr(\op S\op T)
  =\sum_{j=1}^m\Tr(\op\sigma_j\op T)=m.
\]
The eigenvalues of $\op T$ are nonnegative, so each is at most $m/c$.
Thus $\F$ is bounded. In finite dimensions, a closed bounded set is compact.

\pagebreak
\para{Why can we choose an extreme minimizer?}
We call $\op T\in\F$ an \emph{extreme point} if it cannot be written
as the midpoint of two distinct operators in $\F$. Continuity and
compactness give a minimizer $\op T_0$. By Minkowski's theorem for compact convex
sets in finite dimensions, $\op T_0$ is a convex combination
$\sum_k a_k\op T_k$ of extreme points, with $a_k>0$ and $\sum_k a_k=1$.
Concavity gives
\[
  f(\op T_0)\ge\sum_k a_k f(\op T_k)\ge f(\op T_0).
\]
The second inequality holds because $\op T_0$ minimizes $f$.
Equality throughout forces every $\op T_k$ in this combination
to attain the same minimum.

\para{Why must every extreme point have rank one?}
Let $\op T\in\F$ be an extreme point and let $r=\rank\op T$. Suppose $r^2>m$.
We will construct distinct operators $\op T_+,\op T_-\in\F$ with midpoint $\op T$.

Consider Hermitian operators $\op D$ supported on the range of $\op T$.
An $r\times r$ Hermitian matrix has $r$ real diagonal entries and
$\binom r2$ complex entries above the diagonal. The entries below
are fixed by conjugation, giving $r+2\binom r2=r^2$ real parameters.

To preserve the trace constraints when we replace $\op T$ by
$\op T\pm\varepsilon\op D$, we need
\[
  \Tr(\op\sigma_j\op D)=0\qquad (1\le j\le m).
\]
Each trace is real because both factors are Hermitian. We have $m$
homogeneous linear equations in $r^2$ real unknowns, so $r^2>m$
guarantees a nonzero solution $\op D$.

On its range, $\op T$ is positive definite. Choose $\varepsilon>0$
so small that every eigenvalue of $\varepsilon\op D$ has absolute
value less than the smallest positive eigenvalue of $\op T$.
Then $\op T_+=\op T+\varepsilon\op D$ and
$\op T_-=\op T-\varepsilon\op D$ are both positive definite on this
range and vanish on its orthogonal complement. They therefore remain
positive semidefinite and supported on the range of $\op P$.
Thus $\op T_+,\op T_-\in\F$. Since $\op D\ne0$, they are distinct,
and $\op T=(\op T_++\op T_-)/2$ contradicts extremality.

Thus $r^2\le m$. This is where we use the limit of three constraints.
Rank two would already require $m\ge4$, and the trace constraints
exclude rank zero. Hence $r=1$. In particular, an extreme minimizer
has the form $\op T=\pr v$ with $\op P\ket v=\ket v$.
\end{proof}

\para{Concavity and a determinant identity.}
On positive definite matrices, $\log\det$ is increasing in the
positive semidefinite order and concave. Let $\op M>0$ and let
$\op D$ be Hermitian. If $z_k$ are the eigenvalues of
$\op M^{-1/2}\op D\op M^{-1/2}$, factoring out $\op M^{1/2}$ gives
\[
 \log\det(\op M+s\op D)=\log\det\op M+\sum_k\log(1+s z_k)
\]
whenever $\op M+s\op D$ is positive definite. The right side is
concave in $s$ and is increasing when $\op D\ge0$.

As in the block determinant argument of Song et al.~\cite[Lemma~3]{SWTF},
we factor out the fixed part $\op M$ and use Sylvester's determinant
identity. This will let us express the determinant after alignment in
terms of the same $\op T$ that fixes the branch weights in~\eqref{eq:normal}.
For any $\op U$ with as many rows as $\op M$,
\begin{equation}\label{eq:update}
 \det(\op M+\op U\op U^*)=\det\op M\,
                \det(\id+\op U^*\op M^{-1}\op U).
\end{equation}
Factor out $\op M^{1/2}$. For $\op W=\op M^{-1/2}\op U$,
$\op W\op W^*$ and $\op W^*\op W$ have the same nonzero eigenvalues
with multiplicities, giving~\eqref{eq:update}.

\pagebreak[3]
\begin{lemma}[One-site alignment]\label{lem:local}
Let $V$ be any finite set of sites, and define the mixtures as
in~\eqref{eq:states}, with $V$ in place of $\{A,B,C\}$.
Omit the full branch and write
\[
  \op H_0=\sum_{I\subsetneq V} p_I\,\op\varrho_I\otimes\op Q_{I^c},
  \qquad F_t(\op X)=\log\det(t\id+\op X).
\]
Fix $t>0$ and $i\in V$. Suppose at most three proper subsets $I$
with $p_I>0$ contain $i$. By changing only their free states we can
put $\pr{e_i}$ at $i$ in each without increasing $F_t(\op H_0)$.
Any pure factor at another site in a branch is preserved.
\end{lemma}

\begin{proof}
Let $\mathcal J$ consist of the positive-weight proper subsets
containing $i$. If $\mathcal J$ is empty we are done. Put $i$ first
and separate the fixed terms from the ones we may change,
\[
 \op H_0=\op Q_i\otimes\op R+\op X,\qquad
 \op X=\sum_{I\in\mathcal J}p_I\,\op\varrho_I\otimes\op Q_{I^c}.
\]
Here $\op R\ge0$ acts on the other sites. The same map $\op L$ at
$i$ in every affected branch changes the whole sum $\op X$ to
$(\op L\otimes\id)\op X(\op L^*\otimes\id)$.

\para{Why align with $\ket{e_i}$?}
Write $\op M=t\id+\op Q_i\otimes\op R$ for the fixed part including
the shift. By~\eqref{eq:update} with $\op U=\op X^{1/2}$,
\[
 F_t(\op H_0)=\log\det\op M+
   \log\det(\id+\op X^{1/2}\op M^{-1}\op X^{1/2}).
\]
On a product of eigenvectors of $\op Q_i$ and $\op R$ with eigenvalues
$q$ and $r$, the inverse $\op M^{-1}$ acts by $(t+qr)^{-1}$.
For fixed $r\ge0$, this is smallest at $q=q_i$. Hence
\[
 \op M^{-1}\ge\id\otimes\op B,\qquad
 \op B=(t\id+q_i\op R)^{-1}.
\]
The two operators agree on $\ket{e_i}\otimes\ket w$ for every vector
$\ket w$ in the Hilbert space $\HH_{V\setminus\{i\}}$ of the remaining sites.
Using $\id\otimes\op B$ in the determinant gives a lower bound by
monotonicity. Once we align the affected branches at $i$, their
contribution lies entirely in the subspace where the bound is exact.

\para{A common objective for both sums.}
Form $\op P$ and $\F$ as in Lemma~\ref{lem:rank} from the reduced states
$\op\sigma_I=\Tr_{I\setminus\{i\}}\op\varrho_I$, $I\in\mathcal J$.
To express the lower bound in terms of $\op P\in\F$, we first show
that $\op P\otimes\id$ acts as the identity on the range of
$\op X^{1/2}$. Indeed,
\[
 \Tr\bigl(((\id-\op P)\otimes\id)\op X\bigr)
  =\sum_{I\in\mathcal J}p_I\Tr\bigl((\id-\op P)\op\sigma_I\bigr)=0.
\]
The left side is the sum of squared absolute values of the entries of
$((\id-\op P)\otimes\id)\op X^{1/2}$. Thus between the two copies of
$\op X^{1/2}$ we may replace $\id\otimes\op B$ by $\op P\otimes\op B$.
For $\op T\in\F$ define
\[
 f(\op T)=\log\det\bigl(\id+\op X^{1/2}(\op T\otimes\op B)\op X^{1/2}\bigr).
\]
Our lower bound for the original sum is therefore
\begin{equation}\label{eq:lower}
 F_t(\op H_0)\ge\log\det\op M+f(\op P).
\end{equation}

\para{Choosing the map.}
The matrix inside the determinant in $f$ is positive definite and
depends affinely on $\op T$, so $f$ is continuous and concave.
By Lemma~\ref{lem:rank} it has a minimizer $\pr v$.
Since $\op P\in\F$, we have $f(\pr v)\le f(\op P)$.

\pagebreak[3]
Set $\op L=\ket{e_i}\bra v$. For each $I\in\mathcal J$ use the new state
\begin{equation}\label{eq:newstate}
 \op\varrho'_I=(\op L\otimes\id)\op\varrho_I(\op L^*\otimes\id)
 =\pr{e_i}\otimes
 \bigl((\bra v\otimes\id)\op\varrho_I(\ket v\otimes\id)\bigr).
\end{equation}
This state is positive semidefinite and has trace
$\Tr(\op\sigma_I\pr v)=1$ by~\eqref{eq:constraints}.
Any pure factor at another site passes unchanged through the map.

Let $\op H'_0$ be the new sum. Its determinant update now uses
$\op U=(\op L\otimes\id)\op X^{1/2}$ in~\eqref{eq:update}.
On the range of $\op L\otimes\id$ the inverse $\op M^{-1}$
agrees with $\id\otimes\op B$. Hence
\[
 (\op L^*\otimes\id)\op M^{-1}(\op L\otimes\id)
 =\op L^*\op L\otimes\op B=\pr v\otimes\op B .
\]
Thus $f(\pr v)$ gives the exact change from $\log\det\op M$ for
the new sum. Together with~\eqref{eq:lower} this gives
\[
 F_t(\op H'_0)=\log\det\op M+f(\pr v)
 \le\log\det\op M+f(\op P)\le F_t(\op H_0).\qedhere
\]
\end{proof}

\section{Putting the three sites together}\label{sec:proof}

\begin{proof}[Proof of Theorem~\ref{thm:main}]
Fix $t>0$. We may choose different intermediate states for different $t$,
since the original and aligned mixtures are fixed. First omit the full branch
$V=ABC$. Write $\op H_{0,\al}$ for $\op H_0$ with each free state
replaced by $\pr{e_I}$. Both sums have trace $1-p_V$.

\para{Aligning the proper subsets.}
Alhejji and Knill~\cite[Proposition~IV.5]{AK} align classical strings
one site at a time. Lemma~\ref{lem:local} lets us do the same even for
entangled states. We apply it at $A$, then $B$, then $C$, skipping
zero-weight branches in the following lists.
\[
 \underbrace{A,\ AB,\ AC}_{\text{at }A}\qquad
 \underbrace{B,\ AB,\ BC}_{\text{at }B}\qquad
 \underbrace{C,\ AC,\ BC}_{\text{at }C}.
\]
Each positive-weight singleton is treated once and each such pair
twice. For example, the step at $A$ puts the free state of $AB$ in
the form $\pr{e_A}\otimes\op\tau_B$. The step at $B$ replaces the
density matrix $\op\tau_B$ by $\pr{e_B}$ while preserving $\pr{e_A}$.

For pure inputs, follow the rows of positive weight below. Each arrow
marks a step. A row stays unchanged if the labelled site is absent. The unit vectors $\ket\beta$
on $B$ and $\ket\gamma,\ket{\gamma'}$ on $C$ remain on the second
site after the first is aligned.
{\large
\begin{equation*}
\renewcommand{\arraystretch}{1.45}
\begin{array}{c@{\quad}c@{\ \xrightarrow{\ A\ }\ }c@{\ \xrightarrow{\ B\ }\ }c@{\ \xrightarrow{\ C\ }\ }c}
 AB&\ket{\psi_{AB}}&\ket{e_A}\otimes\ket{\beta}&\ket{e_A}\otimes\ket{e_B}&\ket{e_A}\otimes\ket{e_B}\\
 AC&\ket{\psi_{AC}}&\ket{e_A}\otimes\ket{\gamma}&\ket{e_A}\otimes\ket{\gamma}&\ket{e_A}\otimes\ket{e_C}\\
 BC&\ket{\psi_{BC}}&\ket{\psi_{BC}}&\ket{e_B}\otimes\ket{\gamma'}&\ket{e_B}\otimes\ket{e_C}
\end{array}
\end{equation*}}
Overall phases do not affect the projectors. For mixed inputs the
same argument applies directly to density matrices.

Write $\op H_0^{(1)}$ and $\op H_0^{(2)}$ for the sums after the
first and second steps. Applying Lemma~\ref{lem:local} at each step gives
\begin{equation}\label{eq:proper}
 F_t(\op H_0)\ \ge\ F_t(\op H_0^{(1)})\
    \ge\ F_t(\op H_0^{(2)})\ \ge\ F_t(\op H_{0,\al}).
\end{equation}

\clearpage
\para{Restoring the full branch.}
We bound the largest eigenvalue of $\op H_0$ term by term,
as in~\cite[Proposition~IV.1]{AK}. Recall that
$q_i=\lambda_{\max}(\op Q_i)$. For each $I$ put
$q_I=\prod_{i\in I}q_i=\lambda_{\max}(\op Q_I)$, with $q_\varnothing=1$.
Every density matrix has eigenvalues at most one, so each term of
$\op H_0$ is bounded above by $p_I q_{I^c}\id$. The aligned terms
attain their bounds on the same vector
$\ket{e_V}=\ket{e_A}\otimes\ket{e_B}\otimes\ket{e_C}$. Thus
\[
 \op H_0\le\Lambda\id,\qquad
 \op H_{0,\al}\ket{e_V}=\Lambda\ket{e_V},\qquad
 \Lambda=\sum_{I\subsetneq V}p_I q_{I^c}.
\]

We have compared the two shifted determinants without the full
branch. It remains to compare the factors by which adding that branch
multiplies them. Put $\op N=t\id+\op H_0$. Since
$\op N\le(t+\Lambda)\id$, we have $\op N^{-1}\ge(t+\Lambda)^{-1}\id$.
For $\op Y\ge0$, expanding the product of $1+y_k$ over its eigenvalues
gives $\det(\id+\op Y)\ge1+\Tr\op Y$. Factoring out $\op N^{1/2}$ gives
\begin{align}
 \frac{\det(t\id+\op H)}{\det(t\id+\op H_0)}
 &=\det\bigl(\id+p_V\op N^{-1/2}\op\varrho_V\op N^{-1/2}\bigr)\notag\\
 &\ge 1+p_V\Tr(\op\varrho_V\op N^{-1})
 \ge 1+\frac{p_V}{t+\Lambda}.\label{eq:restore}
\end{align}
In the aligned mixture, $\ket{e_V}$ is an eigenvector of $\op H_{0,\al}$
with eigenvalue $\Lambda$. Adding $p_V\pr{e_V}$ increases just that
eigenvalue by $p_V$. Thus
\[
 \frac{\det(t\id+\op H)}{\det(t\id+\op H_0)}
 \ \ge\ 1+\frac{p_V}{t+\Lambda}
 \ =\ \frac{\det(t\id+\op H_{\al})}{\det(t\id+\op H_{0,\al})}.
\]
By~\eqref{eq:proper} the left denominator is at least the right one.
Both are positive, so the numerators satisfy~\eqref{eq:det}.

\para{From determinants to von Neumann entropy.}
The difference
\[
 \Delta(t)=\log\det(t\id+\op H)-\log\det(t\id+\op H_{\al})
\]
is nonnegative for all $t>0$. Its integral is exactly the entropy difference.
\begin{equation}\label{eq:gap}
 S_1(\op H)-S_1(\op H_{\al})=\int_0^\infty\Delta(t)\,dt .
\end{equation}
To check the formula, write each log determinant as a sum of
$\log(t+x)$ over the eigenvalues $x$ of the unshifted matrix.
For $x\ge0$, the integral up to $R>0$ is
\begin{align*}
 \int_0^R \log(t+x)\,dt
 &=(R+x)\log(R+x)-R-x\log x\\
 &=R\log R-R+x(1+\log R)-x\log x+O(R^{-1})
\end{align*}
as $R\to\infty$. The first line includes $x=0$ by the convention
$0\log0=0$. The terms independent of $x$ cancel when we subtract
the two sums because the dimensions agree. The linear terms cancel
because the traces agree. This gives~\eqref{eq:gap}, hence
$S_1(\op H)\ge S_1(\op H_{\al})$.

If the entropies agree, the continuous nonnegative function
$\Delta$ must vanish at every $t>0$. The two shifted determinants
then agree as polynomials in $t$. Their roots are the negatives
of the eigenvalues, with multiplicities, so the spectra agree.
Conversely, equal spectra give equal entropies.

\clearpage
\para{Other R\'enyi orders.}
For $0<\alpha<2$, $\alpha\ne1$, we use Sra's integral formulas
for $x^\alpha$~\cite[Eqs.~(2.6)--(2.7)]{Sra} with the change of
variable $t\mapsto1/t$. For $x>0$, $t^{\alpha-1}\log(1+x/t)$
behaves like $x t^{\alpha-2}$ at infinity, so we need to cancel the
linear term for $\alpha>1$. Equal traces let us do this without
changing the comparison~\cite[Proposition~11]{SWTF}. With $u=x/t$,
choose the sign to keep the integrand positive,
\[
 k_\alpha(u)=
 \begin{cases}
   \log(1+u),&0<\alpha<1,\\
   u-\log(1+u),&1<\alpha<2.
 \end{cases}
\]
As $u\downarrow0$, $u-\log(1+u)$ is of order $u^2$. For $x\ge0$,
\begin{equation}\label{eq:powers}
 \int_0^\infty t^{\alpha-1} k_\alpha(x/t)\,dt
     =c_\alpha x^\alpha,
 \qquad c_\alpha=\int_0^\infty t^{\alpha-1} k_\alpha(1/t)\,dt>0.
\end{equation}
As $t\downarrow0$, $k_\alpha(1/t)$ grows at most logarithmically
for $\alpha<1$ and as $O(t^{-1})$ for $\alpha>1$. At infinity the
bounds are $O(t^{-1})$ and $O(t^{-2})$, respectively. This gives
convergence. Substitute $t=xs$ for $x>0$. Both sides vanish for $x=0$.

Sum over each spectrum and subtract. In $\log(1+x/t)=\log(t+x)-\log t$,
the $\log t$ terms cancel because the dimensions agree. The $x/t$
terms cancel because the traces agree. Thus
\begin{equation}\label{eq:powersign}
 c_\alpha\bigl(\Tr(\op H^\alpha)-\Tr(\op H_{\al}^\alpha)\bigr)
 =
 \begin{cases}
  \displaystyle\phantom{-}\int_0^\infty t^{\alpha-1}\Delta(t)\,dt,
       &0<\alpha<1,\\[4pt]
  \displaystyle-\int_0^\infty t^{\alpha-1}\Delta(t)\,dt,
       &1<\alpha<2.
 \end{cases}
\end{equation}
By~\eqref{eq:powersign} the first trace is at least the second for
$0<\alpha<1$ and at most the second for $1<\alpha<2$. Taking logarithms and dividing by
$1-\alpha$ gives~\eqref{eq:ent}. Continuity gives order two. As $\alpha\downarrow0$,
$x^\alpha$ tends to one for $x>0$ and stays zero for $x=0$, so
the trace power tends to the rank.
\end{proof}

\section{More than three sites}\label{sec:many}

\begin{corollary}[Sparse families of subsets]\label{cor:sparse}
For any finite $V$, Theorem~\ref{thm:main} holds if each site
belongs to at most three proper subsets of positive weight.
The full set may have any probability.
\end{corollary}
\begin{proof}
Omit the full branch. Lemma~\ref{lem:local} preserves the weights
and all previously aligned factors. Induction over the sites gives
$F_t(\op H_0)\ge F_t(\op H_{0,\al})$. The full branch comparison
and entropy integrals work for any number of sites.
\end{proof}

On a cycle allow only singletons, adjacent pairs, the empty set and
the full set. Apart from the full set, each site occurs only in its
singleton and the two incident pairs.

\para{Where the induction stops.}
Each of $n$ sites lies in $2^{n-1}-1$ proper subsets.
For $n=4$ with positive weights, the dimension count in the proof
of Lemma~\ref{lem:rank} bounds the rank $r$ of an extreme point by
$r^2\le7$, allowing rank two. Four of the seven constraints at $A$
can already exclude rank one. Use Chiribella's four vectors~\cite[Sec.~4.2,
before Eq.~(35)]{Chir}, whose projectors span the Hermitian matrices
on a qubit. In an orthonormal basis of $A$, let the reductions of
$A,AB,AC,AD$ project onto $\ket0$, $\ket1$,
$(\ket0+\ket1)/\sqrt2$ and $(\ket0+\mathrm i\ket1)/\sqrt2$,
respectively. In~\eqref{eq:normal}, $A,AB$ fix the diagonal entries
of $\op T$ at one, and $AC,AD$ force the real and imaginary parts
of its off-diagonal entry to vanish. Thus $\op T=\id$. This rules out
a common rank-one map and gives no counterexample to alignment.

\pagebreak[3]
\section{Which preparations minimize entropy?}\label{sec:equal}

We began by asking whether entangling the chosen spins could lower
the entropy. Theorem~\ref{thm:main} rules this out. But can entangling
the chosen spins yield the same entropy as alignment?

Suppose the source chooses only $AB$ and $ABC$, both with positive
probability. Prepare $AB$ in the same pure state $\pr u$ in both
branches, and put $C$ in $\pr{e_C}$ when it is free. Then
\[
 \op H=\pr u\otimes\bigl(p_{AB}\op Q_C+p_{ABC}\pr{e_C}\bigr).
\]
The nonzero eigenvalues come entirely from the factor on $C$.
Taking $\ket u=\ket{e_{AB}}$ gives the aligned mixture, so every
choice of $\ket u$ attains the minimum, including an entangled one.

\para{Sites chosen together.}
The source never selects $A$ without $B$ or $B$ without $A$, so we
can treat them as one system. Moreover, both are always free.
Neither $\op Q_A$ nor $\op Q_B$ appears in the mixture to constrain
the choice of $\ket u$.

For a finite set $V$, write $\mathcal S=\{I\subseteq V:p_I>0\}$.
Group two sites in the same \emph{class} if every branch in
$\mathcal S$ either selects both or selects neither. Thus
\[
 i\sim j\quad\Longleftrightarrow\quad
 (i\in I\ \Longleftrightarrow\ j\in I)
 \quad\text{for every }I\in\mathcal S .
\]
Each $I\in\mathcal S$ is a union of classes. A class is
\emph{always free} if every such $I$ contains it. For instance, adding
$AC$ to the first row below separates $A$ from $B$ but leaves $A$ always free.
\begin{center}
\setlength{\tabcolsep}{14pt}
\renewcommand{\arraystretch}{1.12}
\begin{tabular}{@{}lll@{}}
\toprule
Branches in $\mathcal S$ & Classes & Always free\\
\midrule
$AB,\ ABC$ & $AB,\ C$ & $AB$\\
$AB,\ AC,\ ABC$ & $A,\ B,\ C$ & $A$\\
$AB,\ AC$ & $A,\ B,\ C$ & $A$\\
$AB,\ AC,\ BC$ & $A,\ B,\ C$ & None\\
\bottomrule
\end{tabular}
\end{center}
At the orders covered below, every minimizer uses the same pure state
on a class whenever it is free. Entanglement is possible only within a class.

\begin{theorem}[Characterization of all optimal preparations]\label{thm:equality}
For $\alpha>0$, consider four conditions.
\begin{enumerate}
 \setlength{\itemsep}{2pt}
 \item[\rm (i)] $S_\alpha(\op H)=S_\alpha(\op H_{\al})$.
 \item[\rm (ii)] $\Tr(\op H^2)=\Tr(\op H_{\al}^2)$.
 \item[\rm (iii)] There are unit vectors $\ket{u_D}\in\HH_D$, one for each
 class $D$ contained in some $I\in\mathcal S$, such that
 \begin{equation}\label{eq:classes}
   \op\varrho_I=
      \bigotimes_{\substack{D\text{ a class}\\D\subseteq I}}\pr{u_D}
       \qquad(I\in\mathcal S).
 \end{equation}
 If any $J\in\mathcal S$ omits $D$, we require
 $\op Q_D\ket{u_D}=q_D\ket{u_D}$, where $q_D=\prod_{i\in D}q_i$.
 \item[\rm (iv)] $\op H=\op U\op H_{\al}\op U^*$ for a unitary $\op U$.
\end{enumerate}
\textup{\textbf{Integer orders.}} For any finite $V$ and any subset
probabilities, $\Tr(\op H^2)\le\Tr(\op H_{\al}^2)$. For each integer
$\alpha\ge2$, we have $S_\alpha(\op H)\ge S_\alpha(\op H_{\al})$
and \textup{(i)--(iv)} are equivalent.

\noindent\textup{\textbf{Orders through two.}} Under Theorem~\ref{thm:main}
or Corollary~\ref{cor:sparse}, the same equivalence holds for each
$0<\alpha\le2$.

Equality at one such order implies equality at all of them.
Zero-weight branches are unrestricted.
\end{theorem}

\pagebreak[3]
\subsection{From entropy to pairwise overlaps}

\begin{proof}[Proof of Theorem~\ref{thm:equality} through order two]
Following Leditzky et al.~\cite[Sec.~6.5, Eqs.~(98)--(99)]{LLSSS},
we write purity as a weighted sum of pairwise overlaps. Alignment
maximizes each overlap. Equality for every pair will determine the
factors in~\eqref{eq:classes}.

\para{Why one entropy suffices.}
At $\alpha=2$, (i) and (ii) are equivalent since
$S_2(\op H)=-\log\Tr(\op H^2)$. For $0<\alpha<2$, the difference
$\Delta(t)$ of the log determinants in Section~\ref{sec:proof}
is continuous and nonnegative by Theorem~\ref{thm:main} or
Corollary~\ref{cor:sparse}. Equality of the entropies gives
\[
 \int_0^\infty t^{\alpha-1}\Delta(t)\,dt=0
\]
by~\eqref{eq:gap} when $\alpha=1$ and by~\eqref{eq:powersign}
otherwise. The weight is strictly positive, so $\Delta(t)=0$ for
every $t>0$. The shifted determinants agree as polynomials. Their
roots give the same eigenvalues with multiplicities, hence the same
purity. This is the only step that uses the determinant comparison.

\para{What contributes to the purity?}
For the rest of the proof let the subset probabilities be arbitrary.
Write $\op X_I=\op\varrho_I\otimes\op Q_{I^c}$ for the state of
branch $I$. Expanding the square gives
\begin{equation}\label{eq:purity}
 \Tr(\op H^2)=
 \sum_{I,J\in\mathcal S}p_Ip_J\,\Tr(\op X_I\op X_J).
\end{equation}
We call $\Tr(\op X_I\op X_J)$ the \emph{overlap} of the two branches.

\para{Comparing $AB$ and $AC$.}
On three sites, only $A$ is free in both of these branches.
\begin{center}
\setlength{\tabcolsep}{16pt}
\renewcommand{\arraystretch}{1.12}
\begin{tabular}{@{}lcc@{}}
\toprule
Site & Branch $AB$ & Branch $AC$\\
\midrule
$A$ & Free & Free\\
$B$ & Free & Background $\op Q_B$\\
$C$ & Background $\op Q_C$ & Free\\
\midrule
Full state & $\op\varrho_{AB}\otimes\op Q_C$ & $\op\varrho_{AC}\otimes\op Q_B$\\
\bottomrule
\end{tabular}
\end{center}
How can we reduce the comparison to $A$ and still account for $B$ and $C$?

We trace out $B$ and $C$ using the backgrounds supplied by the opposite
branches, as in Ahmed, Smith and Wu~\cite[Appendix~A, Eq.~(65)]{ASW}.
This gives two \emph{weighted partial traces} on~$A$,
\begin{align*}
 \op T_{AB,AC}&=\Tr_B\!\left[
  (\id_A\otimes\op Q_B^{1/2})\op\varrho_{AB}
  (\id_A\otimes\op Q_B^{1/2})\right],\\
 \op T_{AC,AB}&=\Tr_C\!\left[
  (\id_A\otimes\op Q_C^{1/2})\op\varrho_{AC}
  (\id_A\otimes\op Q_C^{1/2})\right].
\end{align*}
The first subscript names the free state. The second names the
branch supplying the background.

\para{A product state.}
Suppose $\op\varrho_{AB}=\pr a\otimes\pr b$ for unit vectors
$\ket a$ and $\ket b$. The trace over $B$ gives
\[
 \op T_{AB,AC}
 =\Tr\bigl(\op Q_B^{1/2}\pr b\op Q_B^{1/2}\bigr)\pr a
 =\underbrace{\bra b\op Q_B\ket b}_{\text{overlap at }B}\;
  \underbrace{\pr a}_{\text{state at }A}.
\]
For the background in Section~\ref{sec:problem}, the weight is
$3/4$ for spin up at $B$ and $1/4$ for spin down. An ordinary
partial trace would give $\pr a$ in both cases.

\clearpage
\para{An entangled pair.}
For a product state, weighting changes only the overall factor.
For an entangled pair, it can also change the state left on $A$
after normalization. To see this, write $\ket0$ for spin up and
$\ket1$ for spin down. Keep the same background at $B$ and take
\[
 \ket\psi=\frac{\ket{0}_A\otimes\ket{0}_B+
                    \ket{1}_A\otimes\ket{1}_B}{\sqrt2},
 \qquad \op\varrho_{AB}=\pr\psi,\qquad
 \op Q_B=\tfrac34\pr0+\tfrac14\pr1 .
\]
An ordinary partial trace gives spin up and spin down equal
probability at $A$. In the weighted trace the two factors of
$\op Q_B^{1/2}$ multiply the two diagonal entries by $3/4$ and
$1/4$, respectively. The cross terms vanish when we trace out $B$, since
$\langle 0\mid 1\rangle=0$. Thus on $A$ we obtain
\[
 \Tr_B\op\varrho_{AB}=\tfrac12\pr0+\tfrac12\pr1,
 \qquad
 \op T_{AB,AC}=\tfrac38\pr0+\tfrac18\pr1 .
\]
The trace of $\op T_{AB,AC}$ is $1/2$. After normalization the
probability of spin up at $A$ is $(3/8)/(1/2)=3/4$. Weighting
the spin at $B$ changes the relative probabilities at $A$ because
the two spins are correlated.

For the overlap calculation we keep the operators unnormalized.
The key identity reduces the comparison of the three spins to a
comparison on $A$ alone,
\[
 \underbrace{\Tr(\op X_{AB}\op X_{AC})}_{\text{overlap on }ABC}
 =\underbrace{\Tr(\op T_{AB,AC}\op T_{AC,AB})}_{\text{overlap on }A}.
\]
We prove this below for arbitrary free states as part of a more
general identity.

\para{Weighted partial traces for any two branches.}
As in the reduction to Lemma~1 of~\cite[Sec.~6.5]{LLSSS}, group the
sites according to which of the two branches $I,J\in\mathcal S$ select them,
\[
 \underbrace{K=I\cap J}_{\text{both free}}\qquad
 \underbrace{L=I\setminus J}_{\text{only }I\text{ free}}\qquad
 \underbrace{M=J\setminus I}_{\text{only }J\text{ free}}\qquad
 \underbrace{N=(I\cup J)^c}_{\text{neither free}} .
\]
The operator $\op T_{I,J}$ on the shared sites $K$ records what
remains of $\op\varrho_I$ after weighting the sites in $L$ by the
background supplied by $J$. We define
\[
 \op T_{I,J}=\Tr_L\!\left[
  (\id_K\otimes\op Q_L^{1/2})\op\varrho_I
  (\id_K\otimes\op Q_L^{1/2})\right].
\]
The square roots keep $\op T_{I,J}$ positive semidefinite. Its
trace is the overlap of the reduced state on $L$ with $\op Q_L$,
\[
 0\le \Tr\op T_{I,J}=\Tr\bigl((\Tr_K\op\varrho_I)\op Q_L\bigr)
 \le q_L .
\]
When the trace is positive, $\op T_{I,J}/\Tr\op T_{I,J}$ is the
state on $K$ conditioned on the first outcome of the measurement
in Section~\ref{sec:overlap-equality}. Exchanging $I$ and $J$ gives
$\op T_{J,I}$ on the same space. If $I$ and $J$ are disjoint, both
operators are scalars.

The sites in $N$ receive the same background in both branches,
so they contribute its purity. We will show that
\begin{align}
 \Tr(\op X_I\op X_J)
 &=\Tr(\op Q_N^2)\,\Tr(\op T_{I,J}\op T_{J,I})\notag\\
 &\le\Tr(\op Q_N^2)\,(\Tr\op T_{I,J})(\Tr\op T_{J,I})\notag\\
 &\le\Tr(\op Q_N^2)\,q_Lq_M .
 \label{eq:overlap}
\end{align}
\clearpage
\para{Why the overlap reduces to the shared sites.}
We verify the first line of~\eqref{eq:overlap} by computing the
overlap twice, first on the full system and then on $K$ after
accounting for the backgrounds.

\para{Expanding the free states.}
The free state in branch $I$ acts on $\HH_K\otimes\HH_L$, and the
one in branch $J$ acts on $\HH_K\otimes\HH_M$. Expand each as a sum
of tensor products,
\[
 \op\varrho_I=\sum_r\op U_r\otimes\op R_r,\qquad
 \op\varrho_J=\sum_s\op W_s\otimes\op S_s .
\]
Both $\op U_r$ and $\op W_s$ act on the shared sites $K$.
The matrix $\op R_r$ acts on $L$, and $\op S_s$ acts on $M$.

These expansions are possible even for entangled states. For
example, the projector onto the entangled pair above expands as
\[
 \pr\psi=\frac12\sum_{i,j\in\{0,1\}}
    \bigl(\ket i\bra j\bigr)_A\otimes\bigl(\ket i\bra j\bigr)_B .
\]
The matrices $\ket i\bra j$ have a single nonzero entry, a $1$ in
row $i$ and column $j$. Their tensor products give all the matrix
units on the joint space. Thus any matrix has such an expansion.
The individual factors need not be density matrices.

\para{Taking the trace over all sites.}
Fix one index $r$ and one index $s$. Restore the backgrounds in
both branches. Read across a row to form a tensor product. Read down
a column to see which two matrices are multiplied before taking the
trace.
\begin{center}
\setlength{\tabcolsep}{11pt}
\renewcommand{\arraystretch}{1.25}
\begin{tabular}{@{}lcccc@{}}
\toprule
Sites & $K$ & $L$ & $M$ & $N$\\
\midrule
Term $r$ of $\op X_I$ & $\op U_r$ & $\op R_r$ & $\op Q_M$ & $\op Q_N$\\
Term $s$ of $\op X_J$ & $\op W_s$ & $\op Q_L$ & $\op S_s$ & $\op Q_N$\\
\midrule
Trace of product & $\Tr(\op U_r\op W_s)$ & $\Tr(\op R_r\op Q_L)$
 & $\Tr(\op Q_M\op S_s)$ & $\Tr(\op Q_N^2)$\\
\bottomrule
\end{tabular}
\end{center}
The trace of a tensor product is the product of the traces. To
obtain $\Tr(\op X_I\op X_J)$, multiply the four entries in the
last row and sum over $r$ and $s$.

\para{Tracing out $L$ and $M$ first.}
The weighted partial trace over $L$ leaves $\op U_r$ on $K$
and multiplies it by the scalar
\[
 \Tr(\op Q_L^{1/2}\op R_r\op Q_L^{1/2})=\Tr(\op R_r\op Q_L)
\]
by cyclicity of the trace. Repeating the calculation on $M$ gives
\[
 \op T_{I,J}=\sum_r\Tr(\op R_r\op Q_L)\,\op U_r,
 \qquad
 \op T_{J,I}=\sum_s\Tr(\op Q_M\op S_s)\,\op W_s .
\]
The overlap of these two operators accounts for the columns
$K,L,M$ in the table. Only the common background on $N$ remains,
\[
 \Tr(\op X_I\op X_J)
 =\underbrace{\biggl(\sum_{r,s}\Tr(\op U_r\op W_s)\,
  \Tr(\op R_r\op Q_L)\,\Tr(\op Q_M\op S_s)\biggr)}_{
    \Tr(\op T_{I,J}\op T_{J,I})}
  \,\Tr(\op Q_N^2).
\]
For $AB$ and $AC$, $N$ is empty and the fourth factor is one.

\clearpage
\subsection{Equality in the overlap bound}\label{sec:overlap-equality}

The first inequality in~\eqref{eq:overlap} uses
$\op T_{J,I}\le(\Tr\op T_{J,I})\id_K$, since no eigenvalue of a
positive semidefinite operator exceeds its trace. For the second,
use $\op Q_L\le q_L\id_L$ to obtain
\[
 \Tr\op T_{I,J}
 =\Tr\bigl(\op\varrho_I(\id_K\otimes\op Q_L)\bigr)\le q_L .
\]
For example, $\Tr\op T_{AB,AC}=\Tr((\Tr_A\op\varrho_{AB})\op Q_B)$
measures the overlap at $B$ and is at most $q_B$. Exchanging the
branches gives $\Tr\op T_{J,I}\le q_M$. Alignment attains both
bounds in~\eqref{eq:overlap} since
\[
 \op T_{I,J}=q_L\pr{e_K},\qquad \op T_{J,I}=q_M\pr{e_K}.
\]
Summing~\eqref{eq:overlap} with weights $p_Ip_J$ proves the purity
bound. Every weight in~\eqref{eq:purity} is strictly positive, so
a loss in even one overlap would make the purity strictly smaller.

Assume now that (ii) holds. We have equality in~\eqref{eq:overlap}
for every $I,J\in\mathcal S$. We draw three consequences.

\para{Each free state is pure.}
For $I=J$ we have $K=I$ and $L=M=\varnothing$, so both weighted
partial traces are just $\op\varrho_I$. Cancelling the positive
factor $\Tr(\op Q_{I^c}^2)$ gives $\Tr(\op\varrho_I^2)=1$.
Thus we may write $\op\varrho_I=\pr{\psi_I}$.

\para{Sites free in only one branch.}
Fix $I,J\in\mathcal S$. Since $q_L,q_M>0$, the product of the two
traces can equal $q_Lq_M$ only if each trace reaches its own bound.
In particular, $\Tr\op T_{I,J}=q_L$ means
\[
 \bra{\psi_I}\bigl(\id_K\otimes(q_L\id_L-\op Q_L)\bigr)\ket{\psi_I}=0.
\]
The operator is positive semidefinite, so $\ket{\psi_I}$ lies in its
kernel. On $L$ the vector therefore has support only in the top
eigenspace of $\op Q_L$. Each occurrence of $\op Q_L^{1/2}$ in the
weighted partial trace acts there as multiplication by $\sqrt{q_L}$.
The same argument applies to $M$ in branch $J$, giving
\[
 \frac{\op T_{I,J}}{q_L}=\Tr_L\op\varrho_I,\qquad
 \frac{\op T_{J,I}}{q_M}=\Tr_M\op\varrho_J .
\]

\para{Sites free in both branches.}
Equality in the first bound of~\eqref{eq:overlap} says that these
two reduced states have overlap one. For any density matrices $\op R,\op S$,
\[
 \Tr(\op R\op S)\le\lambda_{\max}(\op R)\Tr\op S
 =\lambda_{\max}(\op R)\le1 .
\]
Equality forces $\op R$ to have eigenvalue one and hence rank one.
The expectation of this rank-one projector in $\op S$ is one, so
$\op S$ is supported on the same line. Thus for some unit vector $\ket w\in\HH_K$,
\[
 \Tr_L\op\varrho_I=\Tr_M\op\varrho_J=\pr w .
\]
The purity of this shared state forces it to factor out of each
branch. Indeed, projecting onto the orthogonal complement of $\ket w$
at $K$ gives
\[
 \bigl\|((\id_K-\pr w)\otimes\id_L)\ket{\psi_I}\bigr\|^2
 =\Tr\bigl((\id_K-\pr w)\pr w\bigr)=0 .
\]
Thus $\ket{\psi_I}=\ket w\otimes\ket v$ for a unit vector $\ket v$
on $L$, and the same $\ket w$ factors out of $\ket{\psi_J}$.

\para{Remark (Naimark embedding).}
In branch $I$, measure $L$ with the two effects $\op E=\op Q_L/q_L$
and $\id_L-\op E$. The first outcome leaves the unnormalized state
$\op T_{I,J}/q_L$ on $K$. At equality its trace is one, so this
outcome is certain. Equivalently, the state on $L$ is supported in
the top eigenspace of $\op Q_L$. The Naimark embedding~\cite[Theorem~2.42,
Eq.~(2.240)]{Watrous}
realizes this measurement on a larger space via $\op E=\op W^*\op P\op W$,
where $\op W$ is an isometry and $\op P$ an orthogonal projector.
Certainty means that the embedded state lies entirely in the range of $\op P$.

\pagebreak[3]
\subsection{One pure state for each class}

Return to the example with branches $AB$ and $ABC$. Comparing them
splits the state on $ABC$ into a pure state on $AB$ and one on $C$.
Now allow a third branch $AC$ with positive probability. The reduction
to $AC$ must also be pure. Since $C$ already factors out, the reduction
to $A$ must itself be pure. This splits the $AB$ factor once more,
\[
 ABC\ \xrightarrow{\ J=AB\ }\ AB\mid C\
 \xrightarrow{\ J=AC\ }\ A\mid B\mid C .
\]
Thus allowing $AC$ rules out entanglement on $AB$ in a purity maximizer.

\para{Splitting a branch.}
As Szalay shows~\cite[Eq.~(18) and Appendix~A.5]{Szalay}, a pure
state that factors over two partitions also factors over their common
refinement. Here each comparison with another branch gives one such partition.
For nonempty $I\in\mathcal S$, start with a single block $I$. For
each $J\in\mathcal S$ in turn, split each current block $D$ into
$D\cap J$ and $D\setminus J$, discarding empty pieces. We claim
that $\op\varrho_I$ remains a product of pure states over the blocks.

Indeed, suppose it factors over the current blocks. Its reduction
to $I\cap J$ is then the tensor product of the reductions to the
pieces $D\cap J$. We have proved that this product is pure. Since
ranks multiply under tensor products, every factor has rank one.
The argument above therefore splits the pure state on each $D$
across the two new pieces. This proves the claim by induction.

\para{Identifying the factors.}
Two sites end up in the same block exactly when no branch in
$\mathcal S$ separates them. The final blocks are therefore the
classes contained in $I$. If two branches contain $D$, they agree
on their intersection. Tracing out the rest of that intersection
gives the same pure state $\pr{u_D}$ on $D$ in both branches.

If a branch $J$ omits $D$, choose $I$ containing $D$. Then
$D\subseteq L=I\setminus J$. We saw that $\ket{\psi_I}$ has support
on $L$ in the top eigenspace of $\op Q_L$. Since the eigenvalues
of $\op Q_L$ are products of local eigenvalues, the largest product
requires a largest eigenvalue at every site. Hence
$\op Q_D\ket{u_D}=q_D\ket{u_D}$. This proves (iii).

\para{Why every such choice works.}
Conversely, assume (iii). We can make all the prescribed choices
by a single change of basis. For each class $D$ that is ever free,
choose a unitary $\op U_D$ sending $\ket{e_D}$ to $\ket{u_D}$.
If $D$ is always free, this is the only requirement. If $D$ sometimes
receives its background, both vectors lie in the top eigenspace of
$\op Q_D$. Rotate within that eigenspace and act as the identity on
its orthogonal complement. This leaves $\op Q_D$ unchanged. On a
class that is never free take $\op U_D=\id_D$.

The same unitary $\op U=\bigotimes_D\op U_D$ now works in every
branch of $\mathcal S$. Conjugating each aligned branch and summing
gives $\op H=\op U\op H_{\al}\op U^*$, proving (iv). The spectra
agree, so (iv) implies (ii) and (i) for every $\alpha>0$.
\end{proof}

\para{Equality in the purity bound.}
For site-dependent backgrounds, the purity bound follows from
Leditzky et al.~\cite[Sec.~6.5, Lemma~1]{LLSSS} or from the overlap
lemma of Alhejji and Knill~\cite[Lemma~A.1]{AK}. Alignment attains
every bound in~\eqref{eq:overlap} simultaneously, so~\eqref{eq:purity} gives
\[
 \max_{(\op\varrho_I)}\Tr(\op H^2)
 =\sum_{I,J\in\mathcal S}p_Ip_J\,q_{I\setminus J}\,q_{J\setminus I}\,
   \Tr\bigl(\op Q_{(I\cup J)^c}^{\,2}\bigr).
\]
Theorem~\ref{thm:equality} adds a complete characterization of the
maximizers, equivalently the minimizers of $S_2$. For any finite set of
sites and any subset probabilities, these are precisely the preparations
in~\textup{(iii)}. Every maximizing mixture is unitarily equivalent to
$\op H_{\al}$.

\clearpage
\subsection{Integer R\'enyi orders on any number of sites}\label{sec:integer}

\begin{proof}[Completion of the proof of Theorem~\ref{thm:equality}]
Fix an integer $m\ge3$ and take $\alpha=m$. We allow any finite set of
sites and any subset probabilities. We will recover equality in each
pairwise overlap from equality of the $m$th moments.

\para{The bound for each product.}
Write $\op X_I^{\al}=\pr{e_I}\otimes\op Q_{I^c}$. For an ordered tuple
$\mathbf I=(I_1,\ldots,I_m)\in\mathcal S^m$, allowing repetitions, put
\[
 p_{\mathbf I}=\prod_{r=1}^m p_{I_r},\qquad
 \op W_{\mathbf I}=\op X_{I_1}\cdots\op X_{I_m},\qquad
 \op W_{\mathbf I}^{\al}=\op X_{I_1}^{\al}\cdots\op X_{I_m}^{\al}.
\]
Alhejji and Knill~\cite[Corollary~IV.6 and Theorem~IV.7]{AK} bound
these products for a common background. Their overlap lemma~\cite[Lemma~A.1]{AK}
allows different backgrounds. Indeed, in a local eigenbasis starting
with $\ket{e_i}$, each $\op Q_i$ has the required block form
$[q_i]\oplus\op B_i$ with $0\le\op B_i\le q_i\id$.
Recall that the trace norm of an arbitrary operator $\op Y$ is
\[
 \|\op Y\|_1=\Tr\sqrt{\op Y^*\op Y}.
\]
Since the trace norm is unitarily invariant and $\|\op\varrho_I\|_1=1$,
the lemma gives
\begin{equation}\label{eq:integer-overlap}
 \operatorname{Re}\Tr\op W_{\mathbf I}
 \le |\Tr\op W_{\mathbf I}|
 \le \|\op W_{\mathbf I}\|_1
 \le \|\op W_{\mathbf I}^{\al}\|_1
 = \Tr\op W_{\mathbf I}^{\al}.
\end{equation}
The last equality holds because the aligned factors commute and are
positive semidefinite. The individual traces on the left can be complex,
but their weighted sum is real. Expanding both powers gives
\[
 \Tr(\op H_{\al}^m)-\Tr(\op H^m)
 =\sum_{\mathbf I\in\mathcal S^m}p_{\mathbf I}
 \bigl(\Tr\op W_{\mathbf I}^{\al}-\operatorname{Re}\Tr\op W_{\mathbf I}\bigr)
 \ge0 .
\]
Since $1-m<0$, this proves $S_m(\op H)\ge S_m(\op H_{\al})$.

\para{Recovering a pairwise overlap.}
Suppose equality holds. Every $p_{\mathbf I}$ is positive, so equality
holds in~\eqref{eq:integer-overlap} for every tuple. For any
$I,J\in\mathcal S$, take $m-1$ copies of $I$ followed by one copy of $J$.
The trace of a product of two positive semidefinite matrices is real, so
\begin{equation}\label{eq:repeated-branch}
 \Tr(\op X_I^{m-1}\op X_J)
 =\Tr\bigl((\op X_I^{\al})^{m-1}\op X_J^{\al}\bigr).
\end{equation}
Put $L=I\setminus J$, $M=J\setminus I$ and $N=(I\cup J)^c$.
Both branches have the factor $\op Q_N$. Removing it leaves
\[
 \op R=\op\varrho_I\otimes\op Q_M,\qquad
 \op S=\op\varrho_J\otimes\op Q_L
 \qquad\text{on }\HH_{I\cup J}.
\]
Cancelling $\Tr(\op Q_N^m)>0$ in~\eqref{eq:repeated-branch} gives
$\Tr(\op R^{m-1}\op S)=\Tr(\op R_{\al}^{m-1}\op S_{\al})$,
where the subscript denotes the aligned choice. Since $\op\varrho_I\le\id$
and $\op Q_M\le q_M\id$, each eigenvalue $x$ of $\op R$ lies in $[0,q_M]$.
Thus $x^{m-1}\le q_M^{m-2}x$ and
$\op R^{m-1}\le q_M^{m-2}\op R$. Taking the trace against $\op S\ge0$ and
using~\eqref{eq:overlap} on $I\cup J$ gives
\[
 \Tr(\op R^{m-1}\op S)
 \le q_M^{m-2}\Tr(\op R\op S)
 \le q_M^{m-1}q_L
 =\Tr(\op R_{\al}^{m-1}\op S_{\al}).
\]
Indeed, $\op R_{\al}\op S_{\al}=q_Mq_L\pr{e_{I\cup J}}$ and
$\op R_{\al}\ket{e_{I\cup J}}=q_M\ket{e_{I\cup J}}$.
The endpoints agree and $q_M>0$, so $\Tr(\op R\op S)=q_Mq_L$.
Restoring $\Tr(\op Q_N^2)$ gives equality in~\eqref{eq:overlap} for
every pair. Summing in~\eqref{eq:purity} proves (ii). Conversely, (ii)
implies (iv), hence (i) at every integer order $m\ge2$.
\end{proof}

\clearpage
\subsection{Consequences of Theorem~\ref{thm:equality}}\label{sec:consequences}

In both corollaries, take any finite set of sites, any subset probabilities
and any integer $\alpha\ge2$. Under Theorem~\ref{thm:main} or
Corollary~\ref{cor:sparse}, we may also take any $0<\alpha\le2$.
By Theorem~\ref{thm:equality}, the minimizers of $S_\alpha$ are exactly
the purity maximizers. We consider only positive-weight branches.

\begin{corollary}[Uniqueness]\label{cor:unique}
Let $F=\bigcap_{I\in\mathcal S} I$ be the set of always-free sites.
Suppose that $\op Q_i$ has a simple largest eigenvalue at every site
that is sometimes free and sometimes receives its background.
A preparation minimizes $S_\alpha$ if and only if there is a unit
vector $\ket{u_F}\in\HH_F$ such that
\[
 \op\varrho_I=\pr{u_F}\otimes\pr{e_{I\setminus F}}
 \qquad(I\in\mathcal S).
\]
The minimizer on $\mathcal S$ is unique exactly when $\dim\HH_F=1$.
In particular, if every site receives its background with positive
probability, only the aligned preparation minimizes $S_\alpha$.
\end{corollary}
\begin{proof}
If $F$ is nonempty, it forms a single class. Condition~\textup{(iii)}
of Theorem~\ref{thm:equality} allows any fixed pure state on $F$.
Every other class $D$ that is ever free receives its background in
some branch. The top eigenspace of $\op Q_D$ is then the line spanned
by $\ket{e_D}$, since each local top eigenspace is one-dimensional.
This gives the stated form in both directions. The only choice is a
pure state on $\HH_F$, which is unique exactly in dimension one.
For $F=\varnothing$ we have $\HH_F=\C$.
\end{proof}

\begin{corollary}[Global consistency]\label{cor:consistency}
In every preparation that minimizes $S_\alpha$, the free states on
positive-weight branches are reductions of one pure state.
There exists a unit vector $\ket\Psi\in\HH_V$ such that
\[
 \op\varrho_I=\Tr_{I^c}\bigl(\pr\Psi\bigr)
 \qquad(I\in\mathcal S).
\]
This holds even when the largest background eigenvalues are degenerate.
\end{corollary}
\begin{proof}
Take the vectors $\ket{u_D}$ from condition~\textup{(iii)} of
Theorem~\ref{thm:equality}. On classes that are never free, set
$\ket{u_D}=\ket{e_D}$.
Put $\ket\Psi=\bigotimes_D\ket{u_D}$. Each $I\in\mathcal S$ is a
union of classes, so tracing out $I^c$ removes exactly the factors
outside $I$ and leaves~\eqref{eq:classes}.
\end{proof}

Requiring a common pure state from the outset therefore preserves
every optimal choice on $\mathcal S$. The source attaches the
prescribed backgrounds after taking the reduction.

\para{An arbitrarily rare branch can exclude every entangled minimizer.}
Start with just $AB$ and $ABC$ and take $\op Q_i=\pr0$ at each site.
In both branches prepare $AB$ in the Bell state
$(\ket{01}+\ket{10})/\sqrt2$. Spin $C$ is up by prescription in $AB$
and by choice in $ABC$. Both branches give the same pure state
$\ket\chi=(\ket{010}+\ket{100})/\sqrt2$, so the entropy is zero.

Now give the empty branch probability $\varepsilon\in(0,1)$ and
multiply the two original probabilities by $1-\varepsilon$.
The source still selects $A$ and $B$ together, but $F$ changes
from $AB$ to $\varnothing$. By Corollary~\ref{cor:unique}, alignment
uniquely minimizes $S_\alpha$ for $\alpha\in(0,2]\cup\{3,4,\ldots\}$.
Keeping the Bell state gives
\[
 \op H_\varepsilon=(1-\varepsilon)\pr\chi+\varepsilon\pr{000},
 \qquad
 S_1(\op H_\varepsilon)=-(1-\varepsilon)\log(1-\varepsilon)
                         -\varepsilon\log\varepsilon,
\]
since $\ket\chi$ and $\ket{000}$ are orthogonal. Alignment still gives
entropy zero. The entropy gap tends to zero with $\varepsilon$, even
though the pair remains maximally entangled in both original branches.

\para{Why exclude order zero?}
If $p_\varnothing>0$ and all $\op Q_i$ are invertible, then
$\op H\ge p_\varnothing\op Q_V>0$. Every mixture has full rank,
so every preparation minimizes $S_0=\log\rank\op H$.

\clearpage
\subsection{The three spins revisited}

For the spins of Section~\ref{sec:problem}, all orders
$\alpha\in(0,2]\cup\{3,4,\ldots\}$ have the same minimizers.
These depend on the probabilities only through $\mathcal S$.
Suppose first that $\mathcal S=\{AB,AC\}$. Each of $B$ and $C$
receives its background in one branch, so it must be spin up in the
other. The two branches must agree on a pure state $\pr u$ at $A$.
The minimizing mixtures are therefore
\[
 \op H=\pr u\otimes
 \bigl(p_{AB}\pr{e_B}\otimes\op Q_C+
       p_{AC}\op Q_B\otimes\pr{e_C}\bigr).
\]
The spin at $A$ can point in any direction because its background
never appears. Now add $BC$, however rarely it occurs. This branch
supplies the background at $A$, fixing the last free choice. The
common state at $A$ must be spin up as well.

For the three equally likely pairs, the four nonzero eigenvalues
from Section~\ref{sec:problem} give
\[
 \min S_1(\op H)
 =-\frac34\log\frac34-3\left(\frac1{12}\log\frac1{12}\right)
 =\log 4-\frac12\log 3 .
\]
At each of these orders, the minimum fixes all three pair states.
Even after we forget which pair was chosen, we know how it was
prepared. Both spins were up.

\section*{Formal verification and acknowledgments}
The ancillary files contain Lean~4 proofs of all eight numbered results.
For Theorem~\ref{thm:equality} and Corollaries~\ref{cor:unique}
and~\ref{cor:consistency}, \texttt{Data.Covered} includes every integer
order $m\ge2$ for arbitrary subset probabilities on any finite set of sites,
as well as $0<\alpha\le2$ under Theorem~\ref{thm:main} or
Corollary~\ref{cor:sparse}.

\begin{center}
\small\renewcommand{\arraystretch}{1.10}
\begin{tabular}{@{}ll@{}}
\toprule
Result & Lean declarations in \texttt{SpinAlignment.Sites}\\
\midrule
Theorem~\ref{thm:main} & \texttt{Data.sparseAlignment} with \texttt{threeSparse}\\
Lemma~\ref{lem:rank} & \texttt{supportGeometry}, \texttt{rankOneOnSupport}\\
Lemma~\ref{lem:local} & \texttt{Data.oneSite}\\
Corollary~\ref{cor:sparse} & \texttt{Data.sparseAlignment}\\
Theorem~\ref{thm:equality}, integer orders & \texttt{Data.integerAlignment}\\
Theorem~\ref{thm:equality}, conditions (i)--(iv) & \texttt{Data.optimalPreparations}\\
Corollary~\ref{cor:unique}, form of the minimizers & \texttt{Data.minimizes\_iff\_alwaysFree}\\
Corollary~\ref{cor:unique}, uniqueness & \texttt{Data.uniqueMinimizer\_iff\_dim}\\
Corollary~\ref{cor:consistency} & \texttt{Data.consistentMinimizer}\\
Corollary~\ref{cor:universal} (Appendix~\ref{sec:universal}) & \texttt{Triangle.universalWithoutMajorization}\\
\bottomrule
\end{tabular}
\end{center}

For integer orders, \texttt{Data.tupleBound} bounds the absolute trace of each product by
Cauchy--Schwarz applied to matrix blocks. The declaration \texttt{Data.integerMomentEquality}
recovers equality in purity. For Corollary~\ref{cor:universal}, \texttt{Triangle.universalRenyi}
proves the entropy bound and \texttt{Triangle.not\_majorized} verifies the
counterexample to majorization in Appendix~\ref{sec:universal}.

\para{Acknowledgments.}
I used Astra~6.3 in OpenAI Codex to help derive and prove Theorem~\ref{thm:equality}
and to formulate and prove Corollaries~\ref{cor:unique}, \ref{cor:consistency}
and~\ref{cor:universal}. This included reducing integer moments to purity,
proving the direct trace estimate in Lean and constructing the explicit
counterexample to majorization in Appendix~\ref{sec:universal}. I also used
Codex for the literature search, manuscript preparation and the development
and checking of the Lean~4 proofs.

\clearpage
\appendix
\section{R\'enyi optimality beyond majorization}\label{sec:universal}

Return to the three equally likely pairs of Section~\ref{sec:problem},
now with the unselected qubit maximally mixed. Song and Chen~\cite[Sec.~II]{SC}
showed that majorization fails in this setting. Does alignment still
minimize every R\'enyi entropy? Theorems~\ref{thm:main} and~\ref{thm:equality}
leave only the noninteger orders above two to consider.

\begin{corollary}[Universal R\'enyi optimality without majorization]\label{cor:universal}
Let $A,B,C$ be qubits with $\op Q_i=\id/2$ and
$p_{AB}=p_{AC}=p_{BC}=1/3$. For all choices of the three pair states,
\[
 S_\alpha(\op H_{\al})\le S_\alpha(\op H)
 \qquad\text{for every real }\alpha\ge0.
\]
Yet the spectrum of $\op H_{\al}$ does not majorize every admissible spectrum.
\end{corollary}

\begin{proof}
\emph{Entropy.} Theorem~\ref{thm:main} covers $0\le\alpha\le2$.
Write $\op M=6\op H=\op P_1+\op P_2+\op P_3$, where each $\op P_i$
is a pair state tensored with the identity on the omitted qubit.
Then $0\le\op P_i\le\id$, $\Tr\op M=6$ and $\op M\le3\id$.
The nonzero eigenvalues of $6\op H_{\al}$ are $3,1,1,1$.

Let $\op E$ project onto the eigenspaces of $\op M$ with eigenvalues
greater than one. Since $\op P_i^2\le\op P_i$ even for mixed states,
\[
 \Tr\bigl(\op E(\op M^2-\op M)\bigr)
 \le\sum_{i\ne j}\operatorname{Re}\Tr(\op E\op P_i\op P_j)
 \le\sum_{i\ne j}\|\op P_i\op P_j\|_1\le6 .
\]
Any two distinct pairs share one qubit and cover all three, so
Alhejji and Knill~\cite[Lemma~A.2]{AK} bound each of the six norms by one.

For $\alpha\ge2$, the function $x^{\alpha-1}$ is convex, so it lies below its chord
on $[1,3]$ and is at most one on $[0,1]$. Thus for $0\le x\le3$,
\[
 x^\alpha\le x+\frac{3^{\alpha-1}-1}{2}\max\{x^2-x,0\}.
\]
Summing and using the projection bound gives
$\Tr(\op M^\alpha)\le6+3(3^{\alpha-1}-1)=3^\alpha+3
=\Tr((6\op H_{\al})^\alpha)$. Since $1-\alpha<0$, this gives the entropy inequality.

\smallskip\noindent\emph{Failure of majorization.}
For an exact check, we give an alternative to the example
of Song and Chen~\cite[Sec.~II]{SC}. Choose the following vectors for
$AB,AC,BC$, respectively.
\[
 \ket{00},\qquad
 \frac{\ket{00}+\ket{11}}{\sqrt2},\qquad
 \frac{2\ket{01}+\ket{11}}{\sqrt5}.
\]
In the computational basis, define three orthogonal vectors by
\[
 \ket u=\ket{000}-\ket{010}-2\ket{101}-2\ket{111},\quad
 \ket v=2\ket{000}+\ket{101},\quad
 \ket w=3\ket{001}+\ket{011}.
\]
Let $\op F$ project onto their span. Their squared norms are $10,5,10$, so
\[
 \Tr(\op F\op H)=\frac16\left(\frac{33}{25}+\frac{93}{50}+
               \frac{47}{25}\right)=\frac{253}{300}>\frac56.
\]
By the Ky Fan maximum principle the three largest eigenvalues of $\op H$
sum to at least this much. Those of $\op H_{\al}$ sum to $5/6$.
\end{proof}

\end{document}